\documentclass[aps,prl,twocolumn,superscriptaddress,nofootinbib,floatfix]{revtex4-2}
\usepackage{amsmath,amssymb,graphicx,bm,xcolor}
\usepackage[colorlinks=true,citecolor=blue,linkcolor=blue,urlcolor=blue]{hyperref}
\graphicspath{{figs/}}

\usepackage[normalem]{ulem}
\usepackage{xcolor}

\let\oldcite\cite
\renewcommand{\cite}[1]{\mbox{\oldcite{#1}}}

\definecolor{sjlcolor}{rgb}{0.55,0.10,0.55}

\begin{document}

\title{Peccei--Quinn Symmetry Restoration During Inflation}

\author{Seung J. Lee}
\email{sjjlee@kias.re.kr}
\affiliation{School of Physics, Korea Institute for Advanced Study, Seoul 02455, Korea}
\author{Sarunas Verner}
\email{verner@uchicago.edu}
\affiliation{Kavli Institute for Cosmological Physics, University of Chicago, Chicago, Illinois 60637, USA}
\author{Bingrong Yu}
\email{bingrong.yu@cornell.edu}
\affiliation{Department of Physics, LEPP, Cornell University, Ithaca, New York 14853, USA}
\date{\today}

\begin{abstract}
We show that inflationary fluctuations can statistically restore the Peccei--Quinn symmetry even when the late-time axion decay constant $f_a$ is much larger than the inflationary Hubble scale $H_I$. An inflaton-dependent metric factor $K(\varphi)$ reduces the effective decay constant to $Kf_a$ and the radial potential barrier by a factor of $K^4$. Monte Carlo simulations on the Euclidean four-sphere show that the field can reach the origin even at strong bare coupling. In lattice simulations without thermal corrections, we find that superhorizon winding persists into radiation
domination. The QCD axion can lose phase coherence during low-scale inflation. For ultralight axions, delayed string reentry can produce a characteristic gravitational wave spectrum, with a larger decay constant yielding a stronger low frequency signal and a lower turnover frequency.
\end{abstract}
\maketitle

{\textbf{Introduction.}}---The cosmology of the QCD axion~\cite{Peccei:1977hh, Peccei:1977ur, Weinberg:1977ma, Wilczek:1977pj} depends on the history of Peccei–Quinn (PQ) symmetry breaking. In the pre-inflationary scenario, the misalignment angle of the axion is nearly uniform across the observable Universe. Its value sets the relic abundance~\cite{Preskill:1982cy, Abbott:1982af, Dine:1982ah}, while inflationary fluctuations around it give rise to isocurvature perturbations~\cite{Fox:2004kb, Hertzberg:2008wr}. If the axion makes up all of the dark matter with an initial angle of order one and a decay constant $f_a \sim 10^{12}\,{\rm GeV}$, cosmic microwave background (CMB) observations limit the inflationary Hubble scale to $H_I\lesssim\mathrm{few}\times10^7\,\mathrm{GeV}$~\cite{Planck:2018jri}. However, this bound assumes that the decay constant during inflation equals its present value. A larger decay constant can be made larger during inflation through various mechanisms~\cite{Verner:2026cbn}, which suppresses angular fluctuations and relaxes this bound~\cite{Linde:1991km, Kasuya:1996ns, Kearney:2016vqw}.

In the post-inflationary scenario, the angle varies randomly between causally disconnected regions and axion strings form~\cite{Kibble:1976sj, Vilenkin:1982ks}. Both misalignment and axion emission from the string--wall network contribute to the relic abundance~\cite{Kawasaki:2014sqa, Gorghetto:2018myk, Gorghetto:2020qws, Buschmann:2021sdq}. Reheating can restore the PQ symmetry if the PQ sector reaches its critical temperature~\cite{Gorghetto:2021fsn}. The inflaton can also stabilize the PQ field at the origin if it induces a mass larger than $\sqrt{\lambda_\rho}\,f_a$, where $\lambda_\rho$ is the PQ quartic coupling~\cite{Dine:1995uk,Bao:2022hsg}. For a canonical PQ field, the typical fluctuation in one Hubble time, $H_I/(2\pi)$, is small compared with $f_a$ when $f_a \gg H_I$. For fixed $H_I/f_a$, the radial potential affects how many $e$-folds it takes to randomize the phase~\cite{Lyth:1992tw,Gorghetto:2023vqu}.

In this \textit{Letter}, we show that inflationary fluctuations can erase a common axion phase and 
generate axion strings for $f_a\gg H_I$ without relying on thermal restoration. To do so, we simply couple the PQ field to the inflaton $\varphi$ through the metric $\tilde g_{\mu\nu}=K^2(\varphi)g_{\mu\nu}$, with $K<1$ during inflation and $K=1$ in the late-time vacuum. The mechanism is general, but our specific choice of $K$ is motivated by supergravity~\cite{Ibanez:1992hc, Kaplunovsky:1993rd}. During inflation, the effective decay constant becomes $f_{\rm eff}=Kf_a$, while $f_a$ still sets the string tension at late times. A similar reduction occurs in Higgs inflation, where it enhances the axion isocurvature~\cite{Rigouzzo:2025ntz,Rigouzzo:2025ycb}.

A smaller decay constant increases the angular fluctuations~\cite{Kobayashi:2016qld}. As long as the field retains a common phase, this can enhance the axion isocurvature, as in Higgs inflation~\cite{Rigouzzo:2025ntz, Rigouzzo:2025ntz}. In previous work, we studied an inflaton-dependent kinetic term and computed axion production, assuming a heavy radial mode~\cite{Lee:2026goz}. Strings, however, require the PQ field to vanish at their cores, so here we follow the radial dynamics as well. With the metric coupling, the radius of the vacuum circle shrinks as $K$ and the barrier at its center decreases as $K^4$. Inflationary fluctuations can then erase the common phase and carry the field through the barrier at the origin~\cite{Lyth:1992tw, Starobinsky:1994bd, Gorghetto:2023vqu}. We call the combination of these two effects \emph{statistical restoration} of the PQ symmetry.

We test this picture in two ways. A large self-coupling could still hold the field on the vacuum circle, and the stochastic estimate cannot rule this out because it assumes a light radial mode. We therefore simulate the PQ field by Monte Carlo on the Euclidean four-sphere, the imaginary-time continuation of de Sitter space. When the phase loses coherence, we find zeros of the field at our large bare quartic coupling. We then follow the field on a lattice through the end of inflation and reheating, neglecting thermal corrections, and find that long strings present when restoration ends survive into radiation domination.

\begin{figure}[t]
\centering
\includegraphics[width=\columnwidth]{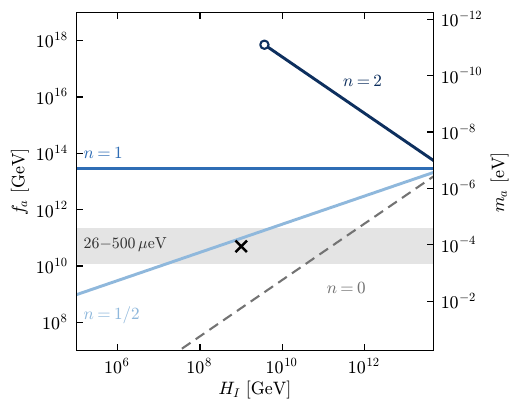}
\caption{
Phase decorrelation of the QCD axion for different modular weights $n$, with $N_*=55$
and $\lambda_R=8$. Each curve marks the critical decay constant
$f_c$ defined by
$\int_{45}^{55}(\Gamma_{\rm FP}/H)\,{\rm d}N=\pi^2/6$, at which the slowest
angular mode retains about $20\%$ of its initial amplitude ten $e$-folds after pivot exit. Below each curve, inflationary fluctuations efficiently
decorrelate the axion phase, potentially realizing the
post-inflationary scenario even for $f_a\gg H_I$. The dashed line shows the canonical case ($n=0$). For $n=1$, $f_c$ is independent of $H_I$ to leading order, while for $n>1$, lowering $H_I$ facilitates phase decorrelation.
The gray band shows the estimated mass range for
post-inflationary axion dark matter~\cite{ParticleDataGroup:2026mpi}.
The right axis gives the zero-temperature
mass~\cite{GrillidiCortona:2015jxo}.
The black cross marks the $n=1$ benchmark discussed in the text. The open circle marks the lower limit on $H_I$ for $n=2$
from the cutoff condition $H_I<K_*\widetilde\Lambda$, assuming
$\widetilde\Lambda=M_{\rm Pl}$. The right edge corresponds
to the BICEP/Keck 95\% upper limit $r_{0.05}<0.036$~\cite{BICEP:2021xfz}. }
\label{fig:fa_HI}
\end{figure}

We take the QCD axion to have domain-wall number one~\cite{Sikivie:1982qv}, so that the string--wall
network can decay. In our model, the value of $K$ when the CMB pivot scale leaves the horizon scales
as $K_*\propto H_I^{\,n}$, where $n$ is the modular weight of the PQ field in the supergravity-motivated kinetic function. For $n=1$ case, the effective decay constant in Hubble units, $K_*f_a/H_I$, is therefore independent of $H_I$ at leading order, and the phase can lose coherence even at low inflationary scales (see Fig.~\ref{fig:fa_HI}). Below the restoration threshold, the QCD axion then follows a post-inflationary history even though $f_a\gg H_I$: the misalignment angle is averaged over, and the isocurvature bound on the pre-inflationary scenario no longer applies.

For ultralight axions, the string network may also produce an observable gravitational wave background~\cite{Ramberg:2019dgi,Chang:2021afa,Gorghetto:2021fsn,Baidya:2025ess}. The bound on the tensor-to-scalar ratio $r$~\cite{BICEP:2021xfz} implies $H_I/(2\pi)\lesssim7.5\times10^{12}\,{\rm GeV}$, well below $f_a$ in all three examples. Thus, a small value of $K$ allows the phase to decorrelate during inflation while keeping the late-time string tension large, and in our examples, a larger $f_a$ increases the string tension. It also makes the barrier rise earlier during inflation, so restoration ends sooner and inflation stretches the strings further apart. If long strings survive, they reenter the horizon later, and the spectrum turns over at a lower frequency.

{\textbf{Setup.}}---We consider a complex PQ field $\chi=\rho\,e^{i\theta}/\sqrt{2}$ with the potential
\begin{equation}
 V_{\rm PQ}(\chi)=\lambda_\rho
 \left(|\chi|^2-\frac{f_a^2}{2}\right)^2\,,
 \label{eq:V}
\end{equation}
which has a minimum at $\rho=f_a$. We take $\chi$ to be a spectator and couple it minimally to the Jordan frame metric $\tilde g_{\mu\nu}=K^2(\varphi)g_{\mu\nu}$~\cite{Damour:1992we}, where $\varphi$ is the inflaton. The metric $g_{\mu\nu}$ and the Hubble rate $H$ refer to the Einstein frame. We assume $K>0$, with $K=1$ at the inflaton minimum, so that $a=f_a\theta$ is the canonical axion field in the late-time vacuum. During inflation $K$ can be much smaller than unity. The mechanism applies to any $K$ with these properties, which can arise in various UV completions. For definiteness, we adopt the form suggested by the matter kinetic terms of supergravity~\cite{Ibanez:1992hc,Kaplunovsky:1993rd}, which fix $K$ up to a single number, the modular weight $n$ of the PQ field [see Eq.~(\ref{eq:K})].

Since $\sqrt{-\tilde g}=K^4\sqrt{-g}$ and $\tilde g^{\mu\nu}=K^{-2}g^{\mu\nu}$, the Einstein frame action is
\begin{equation}
 S_{\rm PQ}=\int {\rm d}^4x\,\sqrt{-g}\,
 \big[K^2|\partial\chi|^2-K^4V_{\rm PQ}(\chi)\big]\,,
 \label{eq:SPQ}
\end{equation}
where $|\partial\chi|^2=g^{\mu\nu}\partial_\mu\chi^*\partial_\nu\chi$ and we use the signature $(+,-,-,-)$. In general, a Jordan frame cutoff $\widetilde\Lambda$ corresponds to $K\widetilde\Lambda$ in the Einstein frame, and for slowly varying $K$, we require $H<K\widetilde\Lambda$.

Assuming a fixed value of $\varphi$, the canonically normalized field $\Phi\equiv K\chi$ has potential $V_E(\Phi)=\lambda_\rho(|\Phi|^2-f_{\rm eff}^2/2)^2$, where $f_{\rm eff}=Kf_a$. For $K<1$, the vacuum circle shrinks to $|\Phi|=f_{\rm eff}/\sqrt{2}$, while the tree level quartic coupling remains $\lambda_\rho$. The barrier between the minimum and the origin therefore falls to
$\Delta V_E\equiv V_E(0)-V_{E,\min}=\lambda_\rho(Kf_a)^4/4$. We assume no additional mass term
$c_HH^2|\Phi|^2$ during inflation. The time dependence of $K$ itself enters the field equation (Supplemental Material, Sec.~\ref{sec:rollingPQ}).

If the inflaton couples only to the kinetic term, $\mathcal L_{\rm PQ}=K^2|\partial\chi|^2-V_{\rm PQ}(\chi)$, the effective decay constant is again given by $Kf_a$. However, the quartic coupling of $\Phi$ is now $\lambda_\rho/K^4$, so the tree-level barrier remains $\lambda_\rho f_a^4/4$.\footnote{For the kinetic coupling alone, the spectator condition at the origin is $\lambda_\rho f_a^4/4\ll3M_{\rm Pl}^2H^2$, with $M_{\rm Pl}$ the reduced Planck mass. The factor $K^4$ in Eq.~\eqref{eq:SPQ} relaxes this bound.}

{\textbf{The PQ scale during inflation.}} To see how $Kf_a$ can fall far below $H_I$ even when $f_a\gg H_I$, we study a $T$-model $\alpha$ attractor~\cite{Kallosh:2013hoa, Kallosh:2013yoa, Carrasco:2015rva, Ellis:2021kad, Ellis:2025zrf} with $V_{\rm inf}\propto Z^2$ along the real trajectory $Z=\tanh[\varphi/(\sqrt{6\alpha}\,M_{\rm Pl})]$.

Our choice of $K$ is motivated by supergravity, although the analysis in this work applies to any form of $K$. Consider the K\"ahler potential
\begin{equation}
 \mathcal K=-3\alpha M_{\rm Pl}^2\ln(1-|Z|^2)
 +(1-|Z|^2)^n|C|^2+\cdots\,,
 \label{eq:Kahler}
\end{equation}
where $Z$ is dimensionless, $C$ is the PQ multiplet, and $n$ is its modular weight in our convention~\cite{Ibanez:1992hc}. We identify $K^2$ with the kinetic coefficient of its scalar component $\chi$, $K^2=\mathcal K_{C\bar C}|_{C=0}=(1-|Z|^2)^n$. Along the real inflaton trajectory, this gives
\begin{equation}
 K(\varphi)=\operatorname{sech}^{n}\!\left(
 \frac{\varphi}{\sqrt{6\alpha}\,M_{\rm Pl}}\right)
 \simeq\left(\frac{3\alpha}{2N}\right)^{n/2},
 \label{eq:K}
\end{equation}
where $N\equiv\ln(a_{\rm end}/a)$ is the number of $e$-folds remaining until the end of inflation. The approximation holds on the slow-roll plateau, $N\gg\alpha$.

We adopt this form of $K$ in the scalar--tensor theory of Eq.~\eqref{eq:SPQ}, where the factor $K^4$ multiplying $V_{\rm PQ}$ follows from the volume element. A full supergravity realization would also require specifying the superpotential and the remaining kinetic couplings. As an example, consider $n=3$ and $\alpha=1/3$, for which a late-time decay constant $f_a=10^{15}\,{\rm GeV}\simeq110\,H_*$ corresponds to only $K_*f_a\simeq0.1\,H_*$ at pivot exit ($N_*=55$).

As the inflaton rolls toward its minimum, $K$ grows for $n>0$, gradually increasing both the effective decay constant and the radial potential barrier. We now investigate how inflationary fluctuations affect the PQ field in this evolving background.
\\ 

{\textbf{Statistical restoration.}}---We first neglect radial fluctuations and set the radial mode to $\rho=f_a$. The angular kinetic term is then $\tfrac12 f_{\rm eff}^2(\partial\theta)^2$. For a light axion and slowly varying $H$ and $K$, the dimensionless power spectrum of angular fluctuations is $\mathcal P_\theta(k)\simeq(H/(2\pi f_{\rm eff}))^2$~\cite{Kobayashi:2016qld}, where $H$ and $f_{\rm eff}$ are evaluated when the mode $k$ exits the horizon.\footnote{When radial fluctuations are included, the angular kinetic term is $\tfrac12 K^2\rho^2(\partial\theta)^2$. 
Therefore, angular fluctuations are enhanced when $\rho<f_a$, and the loss of phase coherence depends on the radial potential.} At the CMB pivot scale $k_*$, this gives $\mathcal P_{\theta,*}\simeq[H_*/(2\pi K_*f_a)]^2$.

Next, we consider Hubble patches that have the same initial phase, $\theta_i$. As modes leave the horizon, the phase in each patch undergoes a random walk. Over an interval of $\Delta N$ $e$-folds, the accumulated phase variance before reducing the angle modulo $2\pi$ is
\begin{equation}
 \sigma_\theta^2 =
 \int_{k_{\min}}^{k_{\max}}
 \mathcal P_\theta(k)\,{\rm d}\ln k
 \simeq \mathcal P_{\theta,*}\Delta N \,,
\end{equation}
where $\Delta N\simeq\ln(k_{\max}/k_{\min})$ and the last expression assumes a nearly scale-invariant spectrum.

Inflationary fluctuations gradually erase the phase coherence between different Hubble patches. We quantify the coherence by the first angular harmonic $|\langle e^{i(\theta-\theta_i)}\rangle|$, which is equal to one for a common phase and vanishes for a uniform distribution. Assuming Gaussian fluctuations gives $|\langle e^{i(\theta-\theta_i)}\rangle|=e^{-\sigma_\theta^2/2}$. As a reference value for the accumulated variance we take $\pi^2/3$, the variance of a uniformly distributed phase on $(-\pi,\pi]$~\cite{LVY:long}. At this point the first harmonic retains $e^{-\pi^2/6}\simeq0.19$ of its initial amplitude. We use this suppression to define the loss of phase coherence.

The scales probed by the CMB and large-scale structure span roughly four decades in wavenumber~\cite{Chabanier:2019eai}. We therefore take $\Delta N=10$ as a benchmark and find
\begin{equation}
 \mathcal P_{\theta,*}\simeq
 \frac{\pi^2}{3\Delta N}\simeq0.33\,,~
 f_c^{(\theta)}\simeq\frac{\sqrt{3\Delta N}}{\pi}
 \frac{H_*}{2\pi K_*}
 \simeq1.7\,\frac{H_*}{2\pi K_*} \,.
\end{equation}

For $f_a< f_c^{(\theta)}$, the phase loses coherence over the interval considered. Whether axion strings form also depends on the radial fluctuations. If the phase winds by $2\pi$ around a closed loop, the PQ field must vanish somewhere on any surface bounded by the loop~\cite{Linde:1990yj}. We therefore ask whether inflationary fluctuations can drive the radial field to the origin.

\begin{figure}[t!]
\centering
\includegraphics[width=1.00\columnwidth]{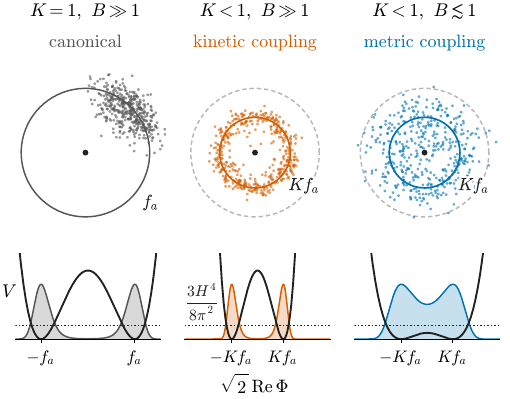}
\caption{
Schematic plot of our mechansim.
The upper panels illustrate the field values in different
Hubble patches in the $\sqrt{2}\Phi$ plane.
The lower panels illustrate the potential (black) and the
probability density (shaded) along the real axis. 
The dotted line denotes
$3H^4/(8\pi^2)$. Compared with the canonical case (left),
both the kinetic (middle) and metric (right) couplings
shrink the vacuum circle from $f_a$ (dashed) to $Kf_a$
(solid). We note that the kinetic coupling leaves 
the potential barrier at the origin unchanged, 
whereas the metric coupling suppresses it by a 
factor of $K^4$.}
\label{fig:schematic}
\end{figure}

Let $\Phi_0$ be the canonical PQ field averaged over a Hubble patch. We approximate its potential at the Hubble scale by $V_{\rm eff}(\Phi_0)=\lambda_R(|\Phi_0|^2-f_{\rm eff}^2/2)^2$, where $\lambda_R$ is the renormalized quartic coupling. For constant $\varphi$ and $H$, the stationary solution of the Fokker--Planck equation gives the probability density $P(\Phi_0)\propto\exp[-8\pi^2 V_{\rm eff}(\Phi_0)/(3H^4)]$~\cite{Starobinsky:1994bd,Hawking:1981fz}.
For our quartic potential, we find
\begin{equation}
\begin{aligned}
 P(\Phi_0)&\propto\exp\!\left[-B\!\left(
 \frac{2|\Phi_0|^2}{f_{\rm eff}^2}-1\right)^2\right],\\
 B&\equiv\frac{8\pi^2\Delta V_{\rm eff}}{3H^4}
 =\frac{2\pi^2\lambda_R}{3}
 \left(\frac{f_{\rm eff}}{H}\right)^4,
\end{aligned}
 \label{eq:B}
\end{equation}
where $B$ is the dimensionless potential barrier and $\lambda_R$ is the quartic coupling renormalized at the Hubble scale. The probability density per unit field-space area at the origin is $e^{-B}$ times that on the vacuum circle. When $B\gg1$, radial fluctuations are suppressed, while for $B\lesssim1$ the field explores the origin (Fig.~\ref{fig:schematic}).

We can now ask how large the radial barrier is when the phase loses coherence. To incorporate radial fluctuations, we solve the Fokker--Planck equation for both real components of $\Phi$ at fixed $\varphi$ and $H$~\cite{Starobinsky:1994bd,Markkanen:2019kpv,Gorghetto:2023vqu}.
At late times, the order parameter decays as $|\langle e^{i\theta}\rangle|\propto e^{-\Gamma_{\rm FP}t}$. If we neglect radial fluctuations, we recover $\Gamma_{\rm FP}/H=\mathcal P_\theta/2$.

For a slowly varying background, we simply integrate the instantaneous decay rate from $N_i$ to $N_f=N_i-10$. As in the fixed radius approximation, we require the same suppression of this mode, $e^{-\pi^2/6}$, and find
\begin{equation}
 \int_{N_f}^{N_i}\frac{\Gamma_{\rm FP}}{H}\,{\rm d}N
 \simeq \frac{\pi^2}{6}\,.
 \label{eq:FPcross}
\end{equation}
For $\Delta N=10$ and a constant background, this then reduces to $\Gamma_{\rm FP}/H=\pi^2/60\simeq0.16$. Thus, the fastest decay in the quartic model occurs as $f_{\rm eff}/H\to0$, where $\Gamma_{\rm FP}/H\simeq0.11\sqrt{\lambda_R}$~\cite{Gorghetto:2023vqu}. The ten-$e$-fold criterion thus requires $\lambda_R\gtrsim2.3$ (Supplemental Material, Sec.~\ref{sm:fixedrate}). Weaker couplings can erase the phase over a longer interval.

Once we include radial fluctuations, the decay rate depends on both $f_{\rm eff}/H$ and $\lambda_R$. At fixed $H$, $K$, and $\lambda_R$ we solve Eq.~\eqref{eq:FPcross} for $f_{\rm eff}/H$ and use Eq.~\eqref{eq:B} to find the height of the radial barrier. For $\lambda_R=8$, the example used below, we find $f_{\rm eff}/H\simeq0.32$ and $B\simeq0.57$. At the same decay rate the stochastic estimate gives $B=1$ for $\lambda_R\simeq4\pi$. The light field approximation is already marginal at $\lambda_R=8$, where the radial mass at the minimum, $m_\rho=\sqrt{2\lambda_R}\,f_{\rm eff}$, is about $1.3H$ at the loss of phase coherence and $1.5H$ at $B=1$.

\textbf{Nonperturbative test of restoration.}---To determine whether a large quartic coupling can keep the PQ field away from the origin as the phase loses coherence, we now relax the assumption that the radial field is light. We treat the inflationary background as de Sitter space and hold $H$ and $\varphi$ fixed. Upon continuation to imaginary time, de Sitter space becomes a four-sphere of radius $H^{-1}$~\cite{Rajaraman:2010xd,Gorbenko:2019rza}. The positive Euclidean weight $e^{-S_E}$ allows us to sample the PQ field by Monte Carlo~\cite{Caravano:2026pfg}. We expand the field in spherical harmonics up to degree $L$, corresponding to an ultraviolet cutoff $\Lambda=H\sqrt{L(L+3)}$.

The bare potential of the canonically normalized field $\Phi=K\chi$ is
$V_0(\Phi)=m_0^2|\Phi|^2+\lambda_0|\Phi|^4$, up to an additive constant. Taking
$\lambda_\rho$ to be the bare quartic coupling in $V_{\rm PQ}(\chi)$ at the same cutoff, we have $\lambda_0=\lambda_\rho/K^4$ for the kinetic coupling alone and $\lambda_0=\lambda_\rho$ for the metric coupling.

To determine how rapidly the phase loses coherence, we consider the two-point functions of the PQ field on the four-sphere. Since $e^{i\theta}=\Phi/|\Phi|$ is undefined at the origin, we use the two operators $\Phi=|\Phi|e^{i\theta}$ and $\Phi|\Phi|^2=|\Phi|^3e^{i\theta}$. Both carry the same phase but depend differently on the radial field. We combine their two-point functions to suppress contributions from faster decaying modes and estimate the slowest angular decay rate $\Gamma_{\rm corr}$~\cite{Bros:1995js,Loparco:2023rug} (Supplemental Material, Sec.~\ref{sm:rateest}).

As in our stochastic calculation, we require the slowest angular mode to decay to $e^{-\pi^2/6}\simeq0.19$ of its initial amplitude over ten $e$-folds. For each cutoff and bare quartic coupling $\lambda_0$, we vary $m_0^2$ and interpolate to $\Gamma_{\rm corr}/H=\pi^2/60$. This procedure requires no fit to the radial distribution. We compare $\Gamma_{\rm corr}$ with the Fokker--Planck rate in the Supplemental Material.

Let $\bar\Phi$ denote the PQ field averaged over the four-sphere. Since the quartic distribution in
Eq.~\eqref{eq:B} fits only part of the scan, we measure the spread of $|\bar\Phi|^2$ directly using the moment ratio $U=\langle|\bar\Phi|^4\rangle/ \langle|\bar\Phi|^2\rangle^2$. Thus, $U-1$ is the variance of $|\bar\Phi|^2$ divided by the square of its mean. For fixed $|\bar\Phi|$, $U=1$, while for a centered isotropic complex Gaussian, $U=2$.

\begin{figure}[t]
\centering
\includegraphics[width=\columnwidth]
{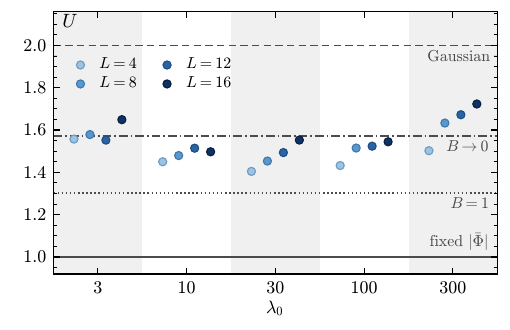}
\caption{Moment ratio
$U=\langle|\bar\Phi|^4\rangle/\langle|\bar\Phi|^2\rangle^2$
of the sphere-averaged PQ field at the loss of phase
coherence, $\Gamma_{\rm corr}/H=\pi^2/60$. The four
points in each column correspond to the same bare
quartic coupling $\lambda_0$ and to $L=4,8,12,16$
from left to right. The solid and dashed lines
correspond to fixed $|\bar\Phi|$ ($U=1$) and a centered
isotropic complex Gaussian ($U=2$), respectively.
The dotted line gives $U=1.30$ for Eq.~\eqref{eq:B}
at $B=1$.}
\label{fig:foursphere}
\end{figure}

At the loss of phase coherence, the distribution of $|\bar\Phi|^2$ remains broad even as $\lambda_0$ increases from 3 to 300 (Fig.~\ref{fig:foursphere}). The central values of $U$ range from $1.40$ to $1.72$, all above the value $U\simeq1.30$ for the quartic distribution at $B=1$. At each of the five bare couplings, the central value of $U$ is larger at $L=16$ than at $L=4$. Slow sampling of the zero mode limits the precision of this comparison at large couplings and cutoffs. All 12 points that pass the sampling checks lie above the $B=1$ reference.

The average field can be small even if the radial field remains at its minimum everywhere. For example, regions with phases $\theta$ and $\theta+\pi$ contribute with opposite signs to $\bar\Phi$. To isolate radial fluctuations, we evaluate the same moment ratio with $\Phi(x)$ instead of $\bar\Phi$. At $L=4$ and our largest bare coupling, $\lambda_0=300$, we find that $U=1.5$, well above the fixed radius value of one.

To see whether the PQ field reaches the origin, we measure the winding of its phase around a closed loop on the four-sphere. Nonzero winding requires the field to vanish somewhere on every disk bounded by the loop. We find such configurations even at our largest bare coupling, $\lambda_0=300$, for $L=4$ (see Supplemental Material). Whether axion strings form during inflation and survive reheating depends on the subsequent spatial evolution of the field.

To follow the PQ field through the end of inflation and reheating, we must account for the time dependence of $K$. For the kinetic coupling alone, both $m_0^2$ and $\lambda_0=\lambda_\rho/K^4$ vary with $K$. Since we vary $m_0^2$ at fixed $\lambda_0$ to obtain the same angular decay rate, our simulations do not determine how the renormalized barrier evolves with $K$. We therefore focus on the metric coupling in Eq.~\eqref{eq:SPQ}, for which the tree level quartic coupling remains $\lambda_\rho$ and the barrier $\lambda_\rho(Kf_a)^4/4$ grows as $K$ approaches unity. We take $\lambda_R=8$ as an independent benchmark. Relating it to the bare couplings on the four-sphere would require a matching calculation.

{\textbf{The QCD axion.}}---Can the QCD axion lose memory of its
initial angle during inflation even for $H_I\ll f_a$? We take the domain-wall number
to be one and denote the Hubble rate at pivot exit by $H_I\equiv H_*$. On the $T$-model plateau,
$H_I^2\simeq 6\pi^2\alpha M_{\rm Pl}^2 A_s/N_*^2$. Eliminating $\alpha$
from Eq.~(\ref{eq:K}) gives
\begin{equation}
 \frac{K_* f_a}{H_I}\simeq
 \frac{f_a}{H_c}\left(\frac{H_I}{H_c}\right)^{n-1},
 \qquad H_c\equiv 2\pi M_{\rm Pl}\sqrt{\frac{A_s}{N_*}}\,. \label{eq:Hc}
\end{equation}
For $N_*=55$ and $A_s=2.1\times10^{-9}$, $H_c\simeq9.45\times10^{13}\,\mathrm{GeV}$. 
Over the ten $e$-folds after pivot exit, $H\simeq H_I$ and $K/K_*\simeq(N_*/N)^{n/2}$. For given $n$ and $\lambda_R$, the decay of the slowest angular mode therefore depends on $f_a$ and $H_I$ only through $K_*f_a/H_I$. Because the phase loses coherence once this ratio is small enough, the critical decay constant scales as $f_c\propto H_I/K_*\propto H_c^nH_I^{1-n}$ (Fig.~\ref{fig:fa_HI}).

For a canonical field ($n=0$), $f_c$ is proportional to $H_I$, while for $n=1/2$ it grows as $\sqrt{H_I}$. At $n=1$, lowering $H_I$ reduces $K_*f_a$ in the same proportion, so the dependence on $H_I$ cancels to leading order. Our Fokker--Planck estimate for $\lambda_R=8$ gives $f_c\simeq2.9\times10^{13}\,{\rm GeV}$ throughout the range shown. The phase can then lose coherence across the entire mass range for standard post-inflationary QCD axion dark matter. For $n>1$, lowering $H_I$ makes decorrelation easier as long as $H_I<K_*\widetilde\Lambda$.

As an example, we take $H_I=10^9\,{\rm GeV}$ and $f_a=5\times10^{10}\,{\rm GeV}$ ($m_a\simeq114\,\mu{\rm eV}$). For $n=1$, the coupling reduces the PQ scale from $50H_I$ to $K_*f_a\simeq5\times10^{-4}H_I$. After ten $e$-folds, the slowest angular mode retains about $5\%$ of its initial amplitude. For $K=1$, the amplitude decreases by less than $0.01\%$ over the same interval (see Supplemental Material).

If the phase randomizes and the string network reaches scaling before the axion starts to oscillate, axion production can proceed as in the usual post-inflationary scenario even for
$f_a\gg H_I$ and  without thermal restoration~\cite{Gorghetto:2023vqu}. This opens the possibility of evading the stringent isocurvature constraint conventionally associated with the pre-inflationary scenario. In our example, however, $K$ varies rapidly near the end of inflation, and it remains unclear whether the strings reach scaling in time. Determining the relic abundance and any residual isocurvature requires following the PQ field through reheating and the QCD epoch.

{\textbf{Evolution of the string network.}}---For the QCD axion benchmarks considered above, the radial barrier remains small throughout most of inflation. However, for larger decay constants, restoration can end well before inflation ends, allowing the subsequent expansion to stretch the string network over superhorizon scales. We now investigate this regime for ultralight axions, for which the resulting string network can produce an observable gravitational wave background.

As the inflaton rolls toward its minimum, the radial barrier grows. For approximately constant $H$ and $\lambda_R$, the quartic estimate in Eq.~\eqref{eq:B} gives $B\propto f_a^4 N^{-2n}$. Let $N_1$ denote the number of $e$-folds remaining when $B=1$, and $f_{\max}$ the value of $f_a$ for which this occurs at CMB pivot exit. We then find
\begin{equation}
 f_{\max}=\frac{H_*}{K_*}
 \left(\frac{3}{2\pi^2\lambda_R}\right)^{1/4},
 \quad N_1\simeq N_*
 \left(\frac{f_a}{f_{\max}}\right)^{2/n}.
 \label{eq:N1}
\end{equation}
Therefore, a larger $f_a$ suppresses excursions to the origin earlier in inflation.

As an example, we take $\lambda_R=8$, for which the stochastic estimate at fixed $H$ and $K$ gives $B<1$ when the phase loses coherence over ten $e$-folds. Relating $\lambda_R$ to the bare coupling $\lambda_0$ in the four-sphere simulations requires a separate matching calculation. For $f_a=10^{15}\,{\rm GeV}$, our numerical solution gives $B=1$ about $23$ $e$-folds before the end of inflation. The suppression of excursions to the origin is gradual, so we use $N_1$ as a reference time to count strings.

We follow the two real components of $\chi$ on periodic lattices with the time-dependent $K$ of Eq.~\eqref{eq:K}. For each of the three benchmarks in Table~\ref{tab:benchmarks}, we simulate 256 realizations of the PQ field. Small string loops can collapse upon horizon reentry~\cite{Gorghetto:2023vqu}. We therefore trace the strings to identify those that wrap around a periodic direction of the simulation box~(Supplemental Material, Sec.~\ref{sm:noise}).

At $N_1$, when $B=1$, we smooth the PQ field over two Hubble radii. We find local winding in all 768 simulation boxes, but only 21 contain a string that wraps around the box. We follow these 21 boxes, keeping the smoothing scale fixed in comoving coordinates. Until $B=2$, we include stochastic fluctuations in the light field approximation. We then evolve the field classically through the end of inflation and reheating. We assume that the PQ sector remains sufficiently cold and weakly coupled to the radiation bath for thermal corrections to the PQ potential to be negligible (see Supplemental Material).

At the end of inflation, 18 of the 21 boxes contain wrapping strings. We find wrapping strings in the same 18 boxes when radiation accounts for $90\%$ of the total energy density. Although we cannot track individual string cores, winding persists through reheating on the superhorizon scales we resolve.

We take long strings to reenter the horizon when the Hubble radius grows to their typical separation. Our estimate of this separation from wrapping strings depends strongly on the size of the simulation box (see Supplemental Material). We therefore use the distance over which the axion phase remains correlated at $N_1$ as an estimate of the string separation.

Now consider two patches with the same phase when their separation first exceeds the Hubble radius at $N_{\rm p}$. Subsequent fluctuations in the two patches are independent. If the slowest angular mode dominates, each patch loses memory of its initial phase at a rate $\Gamma_{\rm FP}$. Thus, their phase correlation $C_\theta=\langle\cos(\theta_1-\theta_2)\rangle$ therefore decays at twice this rate~\cite{Markkanen:2019kpv, Gorghetto:2023vqu}. Next, we define the correlation length at $N_1$ as the separation at which $C_\theta=1/e$. This leads to
\begin{equation}
 \int_{N_1}^{N_{\rm p}}\frac{2\Gamma_{\rm FP}}{H}\,{\rm d}N
 \simeq 1\,.
 \label{eq:decorrelation}
\end{equation}
For all three benchmarks considered, the corresponding scale leaves the horizon about three $e$-folds before $B$ reaches one (see Table~\ref{tab:benchmarks}).

\begin{figure}[t]
\centering
\includegraphics[width=\columnwidth]{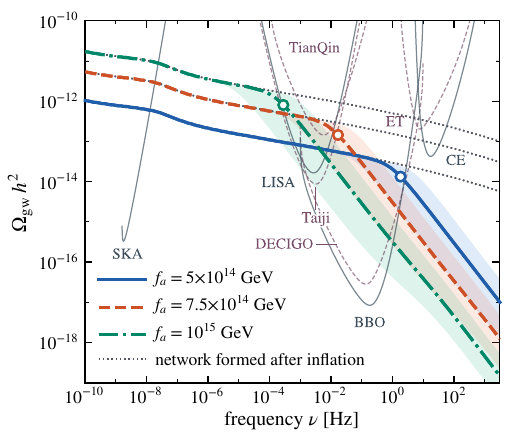}
\caption{Gravitational waves from axion strings for $n=3$,
$\alpha=1/3$ (with tensor-to-scalar ratio $r\simeq1.3\times10^{-3}$), and $\lambda_R=8$,
assuming instantaneous reheating. Thick curves use the horizon reentry scale from Eq.~\eqref{eq:decorrelation}. Dotted curves show the post-inflationary spectra at the same $f_a$. Circles
show the frequency $\nu_{\rm t}$. Bands illustrate uncertainties in string separation and network evolution. Thin curves show power-law integrated sensitivities at unit signal-to-noise ratio for one year of interferometer data or 20 effective years of pulsar timing~\cite{Schmitz:2020syl}.}
\label{fig:gw}
\end{figure}

In the larger simulation boxes, we find phase correlation lengths approximately four times those found from Eq.~\eqref{eq:decorrelation}. If these lengths set the separation of long strings, the strings will reenter the horizon later. For the same number of $e$-folds between reentry and emission, the gravitational wave turnover frequencies are then lower by the same factor and remain within the bands in Fig.~\ref{fig:gw}.

{\textbf{Gravitational waves.}}---In our examples, increasing
$f_a$ from $5\times10^{14}$ to $10^{15}\,{\rm GeV}$ raises the gravitational wave power at $10\,{\rm nHz}$ by a factor of about $17$ and lowers the turnover frequency by nearly four orders of magnitude (see Fig.~\ref{fig:gw} and Table~\ref{tab:benchmarks}).

The string tension grows as $f_a^2$ up to logarithmic corrections, and the low frequency power as $f_a^4$~\cite{Gorghetto:2021fsn}. For larger values of $f_a$, the barrier rises earlier during inflation, giving the strings more time to separate. Late reentry suppresses the high frequency signal, which comes mainly from the earliest emission during radiation domination. A similar suppression occurs for local strings stretched by inflation~\cite{Guedes:2018afo,Cui:2019kkd}.

At low frequencies, the spectrum approaches that of a network
formed after inflation at the same $f_a$~\cite{Gorghetto:2021fsn}.
We define the turnover frequency $\nu_{\rm t}$ as the frequency
at which the power falls to half that of the post-inflationary
network. Since the network takes time to reach scaling, $\nu_{\rm t}$ lies below the redshifted emission peak at reentry. For our three examples with instantaneous reheating, we find 
\begin{equation}
 \nu_{\rm t}\simeq \nu_{\rm end}\,e^{-N_{\rm t}},
 \qquad N_{\rm t}\simeq N_{\rm p}+2\,,
 \label{eq:ft}
\end{equation}
where $\nu_{\rm end}\equiv10(a_{\rm end}/a_0)H_{\rm end}/(2\pi)
\simeq5\times10^8\,{\rm Hz}$ is the redshifted emission peak
at the end of inflation in our model~(Supplemental Material, Sec.~\ref{sm:emission}). The exponential dependence of $\nu_{\rm t}$ on $N_{\rm p}$ explains the strong sensitivity to $f_a$. Doubling $f_a$ in Table~\ref{tab:benchmarks} shifts $N_{\rm p}$ by only $8.5$ $e$-folds, yet lowers the turnover frequency by nearly four orders of magnitude.

In converting the reentry scale to frequency, we approximate $H(N_{\rm p})$ by $H_{\rm end}$. Retaining the change in $H$ raises $\nu_{\rm t}$ by a factor of about $1.8$. All three turnovers remain within the bands in Fig.~\ref{fig:gw} (see Supplemental Material).

Pulsar timing could fix the amplitude of the string background at nanohertz frequencies. Interferometers could then test for a deficit at millihertz or hertz frequencies. For the two larger values of $f_a$, the turnover lies in the band of LISA, TianQin, and Taiji~\cite{LISA:2024hlh, Hu:2018yqb, Luo:2021qji}. A measurement of both the low frequency amplitude and the turnover frequency could therefore probe the PQ scale as well as the inflationary history of the string network.

We assume that $m_a\ll H$ during emission of the nanohertz signal~\cite{Gorghetto:2021fsn}. Near $f_a=10^{15}\,{\rm GeV}$, axions radiated by strings can contribute significantly to dark radiation~\cite{Gorghetto:2021fsn}.

\begin{table}[tb]
\caption{Benchmarks for $n=3$, $\alpha=1/3$, and $\lambda_R=8$.
At $N_1$ ($B=1$), $N_{\rm wrap}$ of the 256 boxes at each $f_a$
contain a wrapping string. The reentry scale exits the horizon at
$N_{\rm p}$. The last two columns give the gravitational wave
power at $10\,{\rm nHz}$ and the turnover frequency
$\nu_{\rm t}$ from Fig.~\ref{fig:gw}.}
\label{tab:benchmarks}
\begin{ruledtabular}
\begin{tabular}{cccccc}
$f_a/(10^{14}\,{\rm GeV})$ & $N_1$ & $N_{\rm wrap}$ &
$N_{\rm p}$ & $\Omega_{\rm gw}h^2$ & $\nu_{\rm t}$\\
\hline
5   & 14.5 & 16 & 17.5 & $6\times10^{-13}$ & $1.8\,{\rm Hz}$\\
7.5 & 18.9 & 3  & 22.0 & $3\times10^{-12}$ & $17\,{\rm mHz}$\\
10  & 22.8 & 2  & 26.0 & $10^{-11}$ & $0.28\,{\rm mHz}$\\
\end{tabular}
\end{ruledtabular}
\end{table}

{\textbf{Conclusions.}}---Inflationary fluctuations can generate axion strings even when $f_a\gg H_I$. The inflaton-dependent metric reduces the PQ scale to $Kf_a$ and multiplies the tree-level radial barrier by $K^4$. In one of our benchmarks, $f_a\simeq110H_I$, yet $K_*f_a\simeq0.1H_I$ at pivot exit.

On the Euclidean four-sphere, the PQ field can reach the origin as the phase loses coherence even at our largest bare quartic coupling. In the $n=3$ lattice simulations with $\lambda_R=8$, superhorizon winding persists into radiation domination in 18 of the 21 boxes that contained a wrapping string at $B=1$. These simulations neglect thermal corrections.

For $n=1$, the ratio $K_*f_a/H_I$ is independent of $H_I$ to leading order. At $\lambda_R=8$, our stochastic calculation predicts that the QCD axion can lose phase coherence across the entire post-inflationary dark matter band even during low-scale inflation. Whether strings form and reach scaling before the axion begins to oscillate remains open.

For ultralight axions, the suppression of the effective PQ scale during inflation allows strings to form even for large $f_a$, while their tension after inflation is set by the full vacuum value of $f_a$. In our benchmarks, a larger $f_a$ also causes the radial barrier to rise earlier during inflation, giving the strings more time to separate. If the strings survive until horizon reentry, a larger $f_a$ therefore leads to a stronger gravitational wave background at nanohertz frequencies but a lower turnover frequency. The main uncertainty in the turnover frequency is the separation of long strings at $B=1$. A measurement of this spectral feature could offer a window into PQ symmetry restoration during inflation.\\

\begin{acknowledgments}
{\textit{ \bf Acknowledgments.}}  S.J.L. is partly supported by the Samsung Science and Technology Foundation under
Project Number SSTF-BA2201-06. The work of S.V. was supported by the Kavli Institute for Cosmological Physics at the University of Chicago.  B.Y. thanks the Hangzhou Institute for Advanced Study for its warm hospitality during a visit in which part of this work was completed.
\end{acknowledgments}

\addcontentsline{toc}{section}{References}
\bibliography{ref} 

@article{BICEP:2021xfz,
	author = "Ade, P. A. R. and others",
	collaboration = "BICEP, Keck",
	title = "{Improved Constraints on Primordial Gravitational Waves using Planck, WMAP, and BICEP/Keck Observations through the 2018 Observing Season}",
	eprint = "2110.00483",
	archivePrefix = "arXiv",
	primaryClass = "astro-ph.CO",
	doi = "10.1103/PhysRevLett.127.151301",
	journal = "Phys. Rev. Lett.",
	volume = "127",
	number = "15",
	pages = "151301",
	year = "2021"
}

@article{Preskill:1982cy,
	author = "Preskill, John and Wise, Mark B. and Wilczek, Frank",
	editor = "Srednicki, M. A.",
	title = "{Cosmology of the Invisible Axion}",
	reportNumber = "HUTP-82-A048, NSF-ITP-82-103",
	doi = "10.1016/0370-2693(83)90637-8",
	journal = "Phys. Lett. B",
	volume = "120",
	pages = "127--132",
	year = "1983"
}

@article{Dine:1982ah,
	author = "Dine, Michael and Fischler, Willy",
	editor = "Srednicki, M. A.",
	title = "{The Not So Harmless Axion}",
	reportNumber = "UPR-0201T",
	doi = "10.1016/0370-2693(83)90639-1",
	journal = "Phys. Lett. B",
	volume = "120",
	pages = "137--141",
	year = "1983"
}

@article{Peccei:1977ur,
	author = "Peccei, R. D. and Quinn, Helen R.",
	title = "{Constraints Imposed by CP Conservation in the Presence of Instantons}",
	reportNumber = "ITP-572-STANFORD",
	doi = "10.1103/PhysRevD.16.1791",
	journal = "Phys. Rev. D",
	volume = "16",
	pages = "1791--1797",
	year = "1977"
}

@article{GrillidiCortona:2015jxo,
    author = "Grilli di Cortona, Giovanni and Hardy, Edward and Pardo Vega, Javier and Villadoro, Giovanni",
    title = "{The QCD axion, precisely}",
    eprint = "1511.02867",
    archivePrefix = "arXiv",
    primaryClass = "hep-ph",
    doi = "10.1007/JHEP01(2016)034",
    journal = "JHEP",
    volume = "01",
    pages = "034",
    year = "2016"
}

@article{Planck:2018jri,
    author = "Akrami, Y. and others",
    collaboration = "Planck",
    title = "{Planck 2018 results. X. Constraints on inflation}",
    eprint = "1807.06211",
    archivePrefix = "arXiv",
    primaryClass = "astro-ph.CO",
    doi = "10.1051/0004-6361/201833887",
    journal = "Astron. Astrophys.",
    volume = "641",
    pages = "A10",
    year = "2020"
}

@article{Carrasco:2015rva,
    author = "Carrasco, John Joseph M. and Kallosh, Renata and Linde, Andrei",
    title = "{Cosmological Attractors and Initial Conditions for Inflation}",
    eprint = "1506.00936",
    archivePrefix = "arXiv",
    primaryClass = "hep-th",
    doi = "10.1103/PhysRevD.92.063519",
    journal = "Phys. Rev. D",
    volume = "92",
    number = "6",
    pages = "063519",
    year = "2015"
}

@article{Kallosh:2013hoa,
    author = "Kallosh, Renata and Linde, Andrei",
    title = "{Universality Class in Conformal Inflation}",
    eprint = "1306.5220",
    archivePrefix = "arXiv",
    primaryClass = "hep-th",
    doi = "10.1088/1475-7516/2013/07/002",
    journal = "JCAP",
    volume = "07",
    pages = "002",
    year = "2013"
}

@article{Kallosh:2013yoa,
    author = "Kallosh, Renata and Linde, Andrei and Roest, Diederik",
    title = "{Superconformal Inflationary $\alpha$-Attractors}",
    eprint = "1311.0472",
    archivePrefix = "arXiv",
    primaryClass = "hep-th",
    doi = "10.1007/JHEP11(2013)198",
    journal = "JHEP",
    volume = "11",
    pages = "198",
    year = "2013"
}

@misc{Ellis:2025zrf,
    author = "Ellis, John and Garcia, Marcos A. G. and Olive, Keith A. and Verner, Sarunas",
    title = "{Constraints on Attractor Models of Inflation and Reheating from Planck, BICEP/Keck, ACT DR6, and SPT-3G Data}",
    eprint = "2510.18656",
    archivePrefix = "arXiv",
    primaryClass = "hep-ph",
    reportNumber = "UMN-TH-4512/25, FTPI-MINN-25/14, KCL-PH-TH/2025-42, CERN-TH-2025-199",
    month = "10",
    year = "2025"
}

@article{Hertzberg:2008wr,
    author = "Hertzberg, Mark P and Tegmark, Max and Wilczek, Frank",
    title = "{Axion Cosmology and the Energy Scale of Inflation}",
    eprint = "0807.1726",
    archivePrefix = "arXiv",
    primaryClass = "astro-ph",
    reportNumber = "MIT-CTP-3950",
    doi = "10.1103/PhysRevD.78.083507",
    journal = "Phys. Rev. D",
    volume = "78",
    pages = "083507",
    year = "2008"
}

@article{Sikivie:1982qv,
    author  = "Sikivie, P.",
    title   = "{Of Axions, Domain Walls and the Early Universe}",
    journal = "Phys. Rev. Lett.",
    volume  = "48",
    pages   = "1156--1159",
    year    = "1982",
    doi     = "10.1103/PhysRevLett.48.1156"
}

@article{Kawasaki:2014sqa,
    author        = "Kawasaki, Masahiro and Saikawa, Ken'ichi and Sekiguchi, Toyokazu",
    title         = "{Axion dark matter from topological defects}",
    eprint        = "1412.0789",
    archivePrefix = "arXiv",
    primaryClass  = "hep-ph",
    journal       = "Phys. Rev. D",
    volume        = "91",
    number        = "6",
    pages         = "065014",
    year          = "2015",
    doi           = "10.1103/PhysRevD.91.065014"
}

@article{Starobinsky:1994bd,
    author  = "Starobinsky, Alexei A. and Yokoyama, Junichi",
    title   = "{Equilibrium state of a selfinteracting scalar field in the De Sitter background}",
    eprint  = "astro-ph/9407016", archivePrefix = "arXiv",
    journal = "Phys. Rev. D", volume = "50", pages = "6357--6368",
    year    = "1994", doi = "10.1103/PhysRevD.50.6357"
}

@article{Linde:1991km,
    author  = "Linde, Andrei D.",
    title   = "{Axions in inflationary cosmology}",
    journal = "Phys. Lett. B", volume = "259", pages = "38--47", year = "1991",
    doi     = "10.1016/0370-2693(91)90130-I"
}

@article{Kasuya:1996ns,
    author  = "Kasuya, S. and Kawasaki, M. and Yanagida, T.",
    title   = "{Cosmological axion problem in chaotic inflationary universe}",
    eprint  = "hep-ph/9608405", archivePrefix = "arXiv",
    journal = "Phys. Lett. B", volume = "409", pages = "94--100", year = "1997",
    doi     = "10.1016/S0370-2693(97)00809-5"
}

@misc{Lee:2026goz,
    author = "Lee, Seung J. and Verner, Sarunas and Yu, Bingrong",
    title = "{Can inflationary axion fluctuations dominate over misalignment?}",
    eprint = "2610.36033",
    archivePrefix = "arXiv",
    primaryClass = "hep-ph",
    month = "10",
    year = "2026"
}

@article{Gorghetto:2023vqu,
    author = "Gorghetto, Marco and Hardy, Edward and Nicolaescu, Horia and Notari, Alessio and Redi, Michele",
    title = "{Early vs late string networks from a minimal QCD axion}",
    eprint = "2311.09315",
    archivePrefix = "arXiv",
    primaryClass = "hep-ph",
    journal = "JHEP",
    volume = "02",
    pages = "223",
    year = "2024"
}

@article{Linde:1990yj,
    author = "Linde, Andrei D. and Lyth, David H.",
    title = "{Axionic domain wall production during inflation}",
    journal = "Phys. Lett. B",
    volume = "246",
    pages = "353--358",
    year = "1990"
}

@article{Hawking:1981fz,
    author = "Hawking, S. W. and Moss, I. G.",
    title = "{Supercooled phase transitions in the very early universe}",
    journal = "Phys. Lett. B",
    volume = "110",
    pages = "35--38",
    year = "1982"
}

@article{Buschmann:2021sdq,
    author = "Buschmann, Malte and Foster, Joshua W. and Hook, Anson and Peterson, Adam and Willcox, Don E. and Zhang, Weiqun and Safdi, Benjamin R.",
    title = "{Dark matter from axion strings with adaptive mesh refinement}",
    eprint = "2108.05368",
    archivePrefix = "arXiv",
    primaryClass = "hep-ph",
    journal = "Nature Commun.",
    volume = "13",
    pages = "1049",
    year = "2022"
}

@article{Gorghetto:2020qws,
    author = "Gorghetto, Marco and Hardy, Edward and Villadoro, Giovanni",
    title = "{More axions from strings}",
    eprint = "2007.04990",
    archivePrefix = "arXiv",
    primaryClass = "hep-ph",
    journal = "SciPost Phys.",
    volume = "10",
    pages = "050",
    year = "2021"
}

@article{Gorghetto:2021fsn,
    author = "Gorghetto, Marco and Hardy, Edward and Nicolaescu, Horia",
    title = "{Observing invisible axions with gravitational waves}",
    eprint = "2101.11007",
    archivePrefix = "arXiv",
    primaryClass = "hep-ph",
    journal = "JCAP",
    volume = "06",
    pages = "034",
    year = "2021"
}

@article{Rajaraman:2010xd,
    author = "Rajaraman, Arvind",
    title = "{On the proper treatment of massless fields in Euclidean de Sitter space}",
    eprint = "1008.1271",
    archivePrefix = "arXiv",
    primaryClass = "hep-th",
    journal = "Phys. Rev. D",
    volume = "82",
    pages = "123522",
    year = "2010"
}

@misc{Guedes:2018afo,
    author = "Guedes, G. S. F. and Avelino, P. P. and Sousa, L.",
    title = "{Signature of inflation in the stochastic gravitational wave background generated by cosmic string networks}",
    eprint = "1809.10802",
    archivePrefix = "arXiv",
    primaryClass = "astro-ph.CO",
    year = "2018"
}

@misc{Cui:2019kkd,
    author = "Cui, Yanou and Lewicki, Marek and Morrissey, David E.",
    title = "{Gravitational wave bursts as harbingers of cosmic strings diluted by inflation}",
    eprint = "1912.08832",
    archivePrefix = "arXiv",
    primaryClass = "hep-ph",
    year = "2019"
}

@unpublished{LVY:long,
    author = "Lee, Seung J. and Verner, Sarunas and Yu, Bingrong",
    title = "{Statistical restoration of a global symmetry during inflation}",
    note = "companion paper, to appear",
    year = "2026"
}

@article{Damour:1992we,
    author = "Damour, Thibault and Esposito-Farese, Gilles",
    title = "{Tensor multiscalar theories of gravitation}",
    reportNumber = "IHES-P-91-93, CPT-91-PE-2542",
    doi = "10.1088/0264-9381/9/9/015",
    journal = "Class. Quant. Grav.",
    volume = "9",
    pages = "2093--2176",
    year = "1992"
}

@article{Ibanez:1992hc,
    author = "Ibanez, Luis E. and Lust, Dieter",
    title = "{Duality anomaly cancellation, minimal string unification and the effective low-energy Lagrangian of 4-D strings}",
    eprint = "hep-th/9202046",
    archivePrefix = "arXiv",
    reportNumber = "CERN-TH-6380-92",
    doi = "10.1016/0550-3213(92)90189-I",
    journal = "Nucl. Phys. B",
    volume = "382",
    pages = "305--361",
    year = "1992"
}

@article{Kaplunovsky:1993rd,
    author = "Kaplunovsky, Vadim S. and Louis, Jan",
    title = "{Model independent analysis of soft terms in effective supergravity and in string theory}",
    eprint = "hep-th/9303040",
    archivePrefix = "arXiv",
    reportNumber = "CERN-TH-6809-93, UTTG-05-93",
    doi = "10.1016/0370-2693(93)90078-V",
    journal = "Phys. Lett. B",
    volume = "306",
    pages = "269--275",
    year = "1993"
}

@article{Kobayashi:2016qld,
    author = "Kobayashi, Takeshi and Takahashi, Fuminobu",
    title = "{Cosmological Perturbations of Axion with a Dynamical Decay Constant}",
    eprint = "1607.04294",
    archivePrefix = "arXiv",
    primaryClass = "hep-ph",
    reportNumber = "SISSA-39-2016-FISI, TU-1026, IPMU16-0118",
    doi = "10.1088/1475-7516/2016/08/056",
    journal = "JCAP",
    volume = "08",
    pages = "056",
    year = "2016"
}

@article{Chabanier:2019eai,
    author = "Chabanier, Sol{\`e}ne and Millea, Marius and Palanque-Delabrouille, Nathalie",
    title = "{Matter power spectrum: from Ly$\alpha$ forest to CMB scales}",
    eprint = "1905.08103",
    archivePrefix = "arXiv",
    primaryClass = "astro-ph.CO",
    reportNumber = "Volume: 489, pages = 2247-2253",
    doi = "10.1093/mnras/stz2310",
    journal = "Mon. Not. Roy. Astron. Soc.",
    volume = "489",
    number = "2",
    pages = "2247--2253",
    year = "2019"
}

@article{Markkanen:2019kpv,
    author = "Markkanen, Tommi and Rajantie, Arttu and Stopyra, Stephen and Tenkanen, Tommi",
    title = "{Scalar correlation functions in de Sitter space from the stochastic spectral expansion}",
    eprint = "1904.11917",
    archivePrefix = "arXiv",
    primaryClass = "gr-qc",
    reportNumber = "IMPERIAL/TP/2019/TM/03",
    doi = "10.1088/1475-7516/2019/08/001",
    journal = "JCAP",
    volume = "08",
    pages = "001",
    year = "2019"
}

@article{Abbott:1982af,
  author  = {Abbott, L. F. and Sikivie, P.},
  title   = {{A Cosmological Bound on the Invisible Axion}},
  journal = {Phys. Lett. B}, volume = {120}, pages = {133--136}, year = {1983},
  doi     = {10.1016/0370-2693(83)90638-X}}

@article{Kibble:1976sj,
  author  = {Kibble, T. W. B.},
  title   = {{Topology of Cosmic Domains and Strings}},
  journal = {J. Phys. A}, volume = {9}, pages = {1387--1398}, year = {1976},
  doi     = {10.1088/0305-4470/9/8/029}}

@article{Vilenkin:1982ks,
  author  = {Vilenkin, A. and Everett, A. E.},
  title   = {{Cosmic Strings and Domain Walls in Models with Goldstone and PseudoGoldstone Bosons}},
  journal = {Phys. Rev. Lett.}, volume = {48}, pages = {1867--1870}, year = {1982},
  doi     = {10.1103/PhysRevLett.48.1867}}

@article{Gorghetto:2018myk,
  author  = {Gorghetto, Marco and Hardy, Edward and Villadoro, Giovanni},
  title   = {{Axions from Strings: the Attractive Solution}},
  journal = {JHEP}, volume = {07}, pages = {151}, year = {2018},
  eprint  = {1806.04677}, archivePrefix = {arXiv}, primaryClass = {hep-ph},
  doi     = {10.1007/JHEP07(2018)151}}

@article{Dine:1995uk,
  author  = {Dine, Michael and Randall, Lisa and Thomas, Scott D.},
  title   = {{Supersymmetry breaking in the early universe}},
  journal = {Phys. Rev. Lett.}, volume = {75}, pages = {398--401}, year = {1995},
  eprint  = {hep-ph/9503303}, archivePrefix = {arXiv},
  doi     = {10.1103/PhysRevLett.75.398}}

@article{Bao:2022hsg,
  author  = {Bao, Yunjia and Fan, JiJi and Li, Lingfeng},
  title   = {{Opening up a Window on the Postinflationary QCD Axion}},
  journal = {Phys. Rev. Lett.}, volume = {130}, pages = {241001}, year = {2023},
  eprint  = {2209.09908}, archivePrefix = {arXiv}, primaryClass = {hep-ph},
  doi     = {10.1103/PhysRevLett.130.241001}}

@article{Kearney:2016vqw,
  author  = {Kearney, John and Orlofsky, Nicholas and Pierce, Aaron},
  title   = {{High-Scale Axions without Isocurvature from Inflationary Dynamics}},
  journal = {Phys. Rev. D}, volume = {93}, pages = {095026}, year = {2016},
  eprint  = {1601.03049}, archivePrefix = {arXiv}, primaryClass = {hep-ph},
  doi     = {10.1103/PhysRevD.93.095026}}

@misc{Rigouzzo:2025ntz,
  author  = {Rigouzzo, Claire and Zell, Sebastian},
  title   = {{No Dark Matter Axion During Minimal Higgs Inflation}},
  eprint  = {2504.02952}, archivePrefix = {arXiv}, primaryClass = {hep-ph}, year = {2025}}

@article{Ramberg:2019dgi,
  author  = {Ramberg, Nicklas and Visinelli, Luca},
  title   = {{Probing the Early Universe with Axion Physics and Gravitational Waves}},
  journal = {Phys. Rev. D}, volume = {99}, pages = {123513}, year = {2019},
  eprint  = {1904.05707}, archivePrefix = {arXiv}, primaryClass = {astro-ph.CO},
  doi     = {10.1103/PhysRevD.99.123513}}

@article{Chang:2021afa,
  author  = {Chang, Chia-Feng and Cui, Yanou},
  title   = {{Gravitational waves from global cosmic strings and cosmic archaeology}},
  journal = {JHEP}, volume = {03}, pages = {114}, year = {2022},
  eprint  = {2106.09746}, archivePrefix = {arXiv}, primaryClass = {hep-ph},
  doi     = {10.1007/JHEP03(2022)114}}

@article{Gorbenko:2019rza,
    author = "Gorbenko, Victor and Senatore, Leonardo",
    title = "{$\lambda \phi^4$ in dS}",
    eprint = "1911.00022",
    archivePrefix = "arXiv",
    primaryClass = "hep-th",
    journal = "",
    month = "10",
    year = "2019"
}

@article{Caravano:2026pfg,
    author = "Caravano, Angelo",
    title = "{Lattice Monte Carlo of $\lambda \phi^4$ on Euclidean de Sitter}",
    eprint = "2610.12547",
    archivePrefix = "arXiv",
    primaryClass = "hep-th",
    journal = "",
    month = "10",
    year = "2026"
}

@article{Bros:1995js,
    author = "Bros, Jacques and Moschella, Ugo",
    title = "{Two point functions and quantum fields in de Sitter universe}",
    eprint = "gr-qc/9511019",
    archivePrefix = "arXiv",
    reportNumber = "SACLAY-SPH-T-94-160",
    doi = "10.1142/S0129055X96000123",
    journal = "Rev. Math. Phys.",
    volume = "8",
    pages = "327--392",
    year = "1996"
}

@article{Loparco:2023rug,
    author = "Loparco, Manuel and Penedones, Joao and Salehi Vaziri, Kamran and Sun, Zimo",
    title = {{The K{\"a}ll{\'e}n-Lehmann representation in de Sitter spacetime}},
    eprint = "2306.00090",
    archivePrefix = "arXiv",
    primaryClass = "hep-th",
    doi = "10.1007/JHEP12(2023)159",
    journal = "JHEP",
    volume = "12",
    pages = "159",
    year = "2023"
}

@article{Verner:2026cbn,
    author = "Verner, Sarunas",
    title = "{Axion isocurvature and the model-building problem of low-scale inflation}",
    eprint = "2607.22809",
    archivePrefix = "arXiv",
    primaryClass = "hep-ph",
    journal = "",
    month = "jul",
    year = "2026"
}

@article{Lyth:1992tw,
    author = "Lyth, David H. and Stewart, Ewan D.",
    title = "{Axions and inflation: String formation during inflation}",
    reportNumber = "LANC-TH-92-03",
    doi = "10.1103/PhysRevD.46.532",
    journal = "Phys. Rev. D",
    volume = "46",
    pages = "532--538",
    year = "1992"
}

@article{Rigouzzo:2025ycb,
    author = "Rigouzzo, Claire and Zell, Sebastian",
    title = "{Nonminimal couplings to gravity and axion isocurvature bounds}",
    eprint = "2512.16754",
    archivePrefix = "arXiv",
    primaryClass = "hep-ph",
    doi = "10.1103/ctll-ggr6",
    journal = "Phys. Rev. D",
    volume = "113",
    number = "12",
    pages = "123502",
    year = "2026"
}

@article{Baidya:2025ess,
    author = "Baidya, Mainak and Ghoshal, Anish and Mota, David F.",
    title = "{Complementary signatures of {\ensuremath{\alpha}}-attractor inflation in CMB and cosmic string gravitational waves}",
    eprint = "2502.03557",
    archivePrefix = "arXiv",
    primaryClass = "astro-ph.CO",
    doi = "10.1103/81v4-pp8q",
    journal = "Phys. Rev. D",
    volume = "111",
    number = "12",
    pages = "123540",
    year = "2025"
}

@article{Schmitz:2020syl,
    author = "Schmitz, Kai",
    title = "{New Sensitivity Curves for Gravitational-Wave Signals from Cosmological Phase Transitions}",
    eprint = "2002.04615",
    archivePrefix = "arXiv",
    primaryClass = "hep-ph",
    reportNumber = "CERN-TH-2020-018",
    doi = "10.1007/JHEP01(2021)097",
    journal = "JHEP",
    volume = "01",
    pages = "097",
    year = "2021"
}

@article{LISA:2024hlh,
    author = "Colpi, Monica and others",
    collaboration = "LISA",
    title = "{LISA Definition Study Report}",
    eprint = "2402.07571",
    archivePrefix = "arXiv",
    primaryClass = "astro-ph.CO",
    journal = "",
    month = "2",
    year = "2024"
}

@article{Hu:2018yqb,
    author = "Hu, Xin-Chun and Li, Xiao-Hong and Wang, Yan and Feng, Wen-Fan and Zhou, Ming-Yue and Hu, Yi-Ming and Hu, Shou-Cun and Mei, Jian-Wei and Shao, Cheng-Gang",
    title = "{Fundamentals of the orbit and response for TianQin}",
    eprint = "1803.03368",
    archivePrefix = "arXiv",
    primaryClass = "gr-qc",
    doi = "10.1088/1361-6382/aab52f",
    journal = "Class. Quant. Grav.",
    volume = "35",
    number = "9",
    pages = "095008",
    year = "2018"
}

@article{Luo:2021qji,
    author = "Luo, Ziren and Wang, Yan and Wu, Yueliang and Hu, Wenrui and Jin, Gang",
    title = "{The Taiji program: A concise overview}",
    doi = "10.1093/ptep/ptaa083",
    journal = "PTEP",
    volume = "2021",
    number = "5",
    pages = "05A108",
    year = "2021"
}

@article{ParticleDataGroup:2026mpi,
    author = "Takahashi, F. and others",
    collaboration = "Particle Data Group",
    title = "{Review of Particle Physics}",
    doi = "10.1142/s0217751x26300115",
    journal = "Int. J. Mod. Phys. A",
    volume = "41",
    number = "22",
    pages = "2630011",
    year = "2026"
}

@article{Peccei:1977hh,
	author = "Peccei, R. D. and Quinn, Helen R.",
	title = "{CP Conservation in the Presence of Instantons}",
	reportNumber = "ITP-568-STANFORD",
	doi = "10.1103/PhysRevLett.38.1440",
	journal = "Phys. Rev. Lett.",
	volume = "38",
	pages = "1440--1443",
	year = "1977"
}

@article{Wilczek:1977pj,
	author = "Wilczek, Frank",
	title = "{Problem of Strong  $P$  and  $T$  Invariance in the Presence of Instantons}",
	reportNumber = "Print-77-0939 (COLUMBIA)",
	doi = "10.1103/PhysRevLett.40.279",
	journal = "Phys. Rev. Lett.",
	volume = "40",
	pages = "279--282",
	year = "1978"
}

@article{Weinberg:1977ma,
	author = "Weinberg, Steven",
	title = "{A New Light Boson?}",
	reportNumber = "HUTP-77/A074",
	doi = "10.1103/PhysRevLett.40.223",
	journal = "Phys. Rev. Lett.",
	volume = "40",
	pages = "223--226",
	year = "1978"
}

@misc{Fox:2004kb,
	author = "Fox, Patrick and Pierce, Aaron and Thomas, Scott D.",
	title = "{Probing a QCD string axion with precision cosmological measurements}",
	eprint = "hep-th/0409059",
	archivePrefix = "arXiv",
	reportNumber = "SLAC-PUB-10030, SU-ITP-03-19, SCIPP-2003-04",
	month = "9",
	year = "2004"
}

@article{Ellis:2021kad,
    author = "Ellis, John and Garcia, Marcos A. G. and Nanopoulos, Dimitri V. and Olive, Keith A. and Verner, Sarunas",
    title = "{BICEP/Keck constraints on attractor models of inflation and reheating}",
    eprint = "2112.04466",
    archivePrefix = "arXiv",
    primaryClass = "hep-ph",
    reportNumber = "KCL-PH-TH/2021-90, CERN-TH-2021-199, ACT-06-21, MI-HET-769,
  UMN-TH-4107/21, FTPI-MINN-21/26",
    doi = "10.1103/PhysRevD.105.043504",
    journal = "Phys. Rev. D",
    volume = "105",
    number = "4",
    pages = "043504",
    year = "2022"
}

\clearpage
\onecolumngrid
\begin{center}
   \textbf{\large SUPPLEMENTAL MATERIAL \\[.2cm] ``Peccei--Quinn Symmetry Restoration During Inflation''}\\[.2cm]
  \vspace{0.05in}
  {Seung J. Lee, Sarunas Verner, and Bingrong Yu}
\end{center}

\setcounter{equation}{0}
\setcounter{figure}{0}
\setcounter{table}{0}
\setcounter{section}{0}
\setcounter{subsection}{0}
\setcounter{page}{1}

\setcounter{secnumdepth}{2}

\renewcommand{\theequation}{S\arabic{equation}}
\renewcommand{\thefigure}{S\arabic{figure}}
\renewcommand{\thetable}{S\arabic{table}}

\renewcommand{\thesection}{\arabic{section}}
\renewcommand{\thesubsection}{\Alph{subsection}}

\onecolumngrid
\section{The PQ field in an evolving inflaton background}
\label{sec:rollingPQ}

Writing $\chi=\rho e^{i\theta}/\sqrt{2}$ in Eq.~\eqref{eq:SPQ} of the Letter, we obtain
\begin{equation}
 S_{\rm PQ}=\int {\rm d}^4x\,\sqrt{-g}\left\{
 \frac{K^2}{2}\left[(\partial\rho)^2+\rho^2(\partial\theta)^2\right]
 -\frac{\lambda_\rho K^4}{4}(\rho^2-f_a^2)^2\right\}.
 \label{eq:SMpolar}
\end{equation}
At $\rho=f_a$ the angular kinetic term gives $f_{\rm eff}=Kf_a$.
Coupling the inflaton only to the kinetic term gives the same $f_{\rm eff}$.
The two cases differ at the origin. With the kinetic coupling alone the barrier
remains $\lambda_\rho f_a^4/4$. In Eq.~\eqref{eq:SMpolar} the volume element
$\sqrt{-\tilde g}=K^4\sqrt{-g}$ reduces it to $\lambda_\rho(Kf_a)^4/4$ for $K<1$.

Since $\mathrm{d}\tilde t=K\,\mathrm{d}t$, a Jordan-frame cutoff $\widetilde\Lambda$
corresponds to $K\widetilde\Lambda$ in the Einstein frame.
For slowly varying $K$ we require $H<K\widetilde\Lambda$.

For fixed $\varphi$ we can absorb $K$ into the field $\Phi=K\chi$.
When the inflaton rolls, $K\partial_\mu\chi=\partial_\mu\Phi-\Phi\,\partial_\mu\ln K$.
We therefore evolve $\chi$ directly. For a homogeneous inflaton in a spatially flat
universe, varying the action with respect to $\chi^*$ gives
\begin{equation}
 \ddot\chi+\left(3H+2\frac{\dot K}{K}\right)\dot\chi
 -\frac{\nabla^2\chi}{a^2}
 +\lambda_\rho K^2(2|\chi|^2-f_a^2)\chi=0\,.
 \label{eq:SMfield}
\end{equation}
Here $a$ and $t$ are the Einstein-frame scale factor and cosmic time. The term
proportional to $\dot K$ follows from differentiating $a^3K^2\dot\chi$. In the
equation for $\Phi$ it appears as a contribution $-(\ddot K+3H\dot K)/K$ to the
mass squared. Simply replacing $f_a$ by $K(t)f_a$ in the canonical potential would
miss this term. In the spatial simulations we replace $\lambda_\rho$ by the
effective quartic coupling $\lambda_R$ in Eq.~\eqref{eq:SMfield}.

\subsection{Inflaton dependence of the PQ scale}
\label{sec:infldependence}

At $C=0$ the K\"ahler potential in Eq.~\eqref{eq:Kahler} of the Letter gives
$\mathcal K_{Z\bar Z}=3\alpha M_{\rm Pl}^2/(1-|Z|^2)^2$ and
$\mathcal K_{C\bar C}=(1-|Z|^2)^n$. Along the real trajectory,
$\mathrm{d}\varphi=\sqrt{2\mathcal K_{Z\bar Z}}\,{\rm d}Z$.
Choosing $\varphi=0$ at $Z=0$ gives $Z=\tanh x$, with
$x=\varphi/(\sqrt{6\alpha}\,M_{\rm Pl})$. Identifying the kinetic coefficient
$\mathcal K_{C\bar C}$ with $K^2$ then gives $K=\operatorname{sech}^n x$.
We use supergravity only to motivate this kinetic coefficient.

For the $T$-model potential $V_{\rm inf}=V_p\tanh^2x$, where $V_p$ is the height
of the plateau, slow roll gives
\begin{equation}
 N\simeq\frac{1}{M_{\rm Pl}^2}\int_{\varphi_{\rm end}}^\varphi
 \frac{V_{\rm inf}}{V_{\rm inf}'}\,{\rm d}\varphi
 =\frac{3\alpha}{2}\left(\sinh^2x-\sinh^2x_{\rm end}\right).
 \label{eq:SMplateau}
\end{equation}
Well out on the plateau $\cosh^2 x\simeq2N/(3\alpha)$, so
$K\simeq(3\alpha/2N)^{n/2}$ and $\dot K/(HK)\simeq n/(2N)$.
Near the end of inflation we evaluate $K$ on the numerical background.

\subsection{Background used in the simulations}
\label{sec:backgroundsim}

Neglecting the PQ contribution to the energy density, we solve
$\ddot\varphi+3H\dot\varphi+V'_{\rm inf}=0$ with
$3M_{\rm Pl}^2H^2=\dot\varphi^2/2+V_{\rm inf}$.
We start on the slow-roll attractor and count back $N_*=55$ $e$-folds from
$\epsilon_H\equiv-\dot H/H^2=1$. We fix $V_p$ by
$H_*^2=8\pi^2M_{\rm Pl}^2 A_s\epsilon_{H,*}$, with $A_s=2.1\times10^{-9}$.
For the spatial simulations ($\alpha=1/3$, $n=3$) we start at $x=3.5$ and find
$H_*\simeq9.1\times10^{12}\,{\rm GeV}$, $K_*\simeq8.9\times10^{-4}$ and
$H_{\rm end}\simeq5.1\times10^{12}\,{\rm GeV}$.

\clearpage
\section{Angular decay in the stochastic approximation}
\label{sec:SMangular}

At fixed radius $\rho=f_a$ the phase undergoes a random walk. For a light axion
and slowly varying $H$ and $K$, the variance accumulated before reducing the phase
modulo $2\pi$ determines all its Fourier components,
\begin{equation}
 \left\langle e^{im(\theta-\theta_i)}\right\rangle
 =e^{-m^2\sigma_\theta^2/2},\qquad
 \sigma_\theta^2=\int\left(\frac{H}{2\pi Kf_a}\right)^2{\rm d}\ln k\,.
 \label{eq:SMfixed}
\end{equation}
The Gaussian average applies because shifting the angle by $2\pi$ leaves
$e^{im\theta}$ unchanged for integer $m$. At our reference variance $\pi^2/3$
the first harmonic retains $e^{-\pi^2/6}$ of its initial amplitude.
A uniform phase would give zero.

\subsection{Radial fluctuations}

Near the origin we use Cartesian fields $\Phi=(\phi_1+i\phi_2)/\sqrt{2}$.
Write $R^2=\phi_1^2+\phi_2^2$, $v=Kf_a$ and $V=\lambda_R(R^2-v^2)^2/4$.
At fixed $H$ and $K$ the light-field probability density per unit field-space
area obeys~\cite{Starobinsky:1994bd,Markkanen:2019kpv,Gorghetto:2023vqu}
\begin{equation}
 \partial_\tau P=\sum_{i=1}^2\partial_i\!
 \left(\frac{\partial_i V}{3H^2}P+\frac{H^2}{8\pi^2}\partial_iP\right),
 \qquad \tau=\ln a,\qquad \partial_i=\frac{\partial}{\partial\phi_i}\,.
 \label{eq:SMFP}
\end{equation}
Setting the current to zero gives $P_{\rm eq}\propto\exp[-8\pi^2V/(3H^4)]$.
The ratio $P_{\rm eq}(0)/P_{\rm eq}(v)=e^{-B}$ compares equal areas in the field
plane. The density per unit radius, $2\pi R P_{\rm eq}(R)$, vanishes at the origin
for any $B$.

Substituting $P=P_{\rm eq}[1+\delta\,u_m(R)e^{im\theta-\gamma\tau}]$ cancels
the drift against the derivative of $P_{\rm eq}$. With
$c_\lambda=\sqrt{2\pi^2\lambda_R/3}$, $z=\sqrt{c_\lambda}\,R/H$,
$b=c_\lambda(v/H)^2=\sqrt B$ and $w=z\exp[-(z^2-b)^2]$, we obtain
\begin{equation}
 -\frac{1}{w}\frac{{\rm d}}{{\rm d}z}
 \left(w\frac{{\rm d}u_m}{{\rm d}z}\right)+\frac{m^2}{z^2}u_m=\eta u_m,
 \qquad \gamma=\frac{\Gamma}{H}=\sqrt{\frac{\lambda_R}{96\pi^2}}\,\eta .
 \label{eq:SMradial}
\end{equation}
We require $u_m\propto z^{|m|}$ at the origin, a finite norm with weight $w$
and vanishing flux at large $z$. The lowest eigenvalue for $|m|=1$ gives
$\Gamma_{\rm FP}$. For $B\gg1$, $w$ peaks near $z^2=b$ and $\eta\simeq1/b$.
We recover $\Gamma_{\rm FP}/H\simeq H^2/(8\pi^2v^2)$, as in Eq.~\eqref{eq:SMfixed}.

\subsection{Rate at fixed background}
\label{sm:fixedrate}

We discretize the flux $w\,{\rm d}u_m/{\rm d}z$ on the faces of 800 equal cells
in $0<z<\sqrt{b+6.5}$. The fastest decay for $v^2\geq0$ occurs at $v=0$,
where $\Gamma_{\rm FP}/H\simeq0.11\sqrt{\lambda_R}$. Reaching
$\Gamma_{\rm FP}/H=\pi^2/60$ therefore requires $\lambda_R\gtrsim2.3$.
At $\lambda_R=8$ the crossing occurs at $v/H\simeq0.32$, or $B\simeq0.57$.
Varying the grid from 400 to 1600 cells leaves this value of $B$ unchanged
at the quoted precision.

\begin{figure}[!htb]
\centering
\includegraphics[width=.55\linewidth]{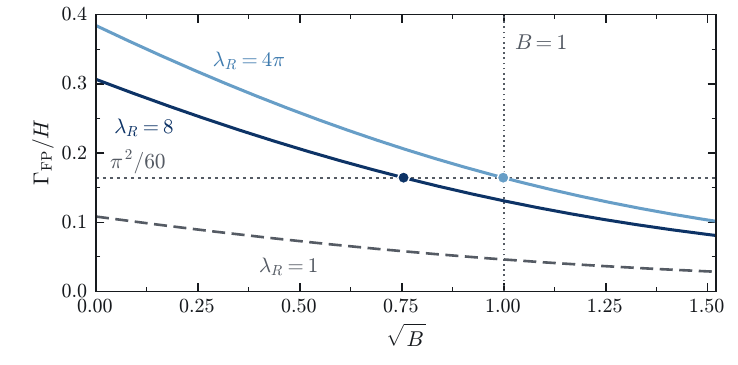}
\caption{Angular decay rate at fixed $H$ and $K$. The circles mark the
crossings of $\Gamma_{\rm FP}/H=\pi^2/60$ for $\lambda_R=8$ and $4\pi$.
At strong coupling the curves extrapolate the light-field approximation.}
\label{fig:smrate}
\end{figure}

For a slowly varying background we integrate the instantaneous rate as in
Eq.~\eqref{eq:FPcross} of the Letter. Since $\mathrm{d}N=-{\rm d}\tau$, the
lower limit is the later time. This approximation neglects mixing between
radial eigenfunctions as $K$ and $H$ change.

\clearpage
\section{Four-sphere simulations}
\label{sm:sphere}

At fixed $H$ and $\varphi$ the continuation $X_0=iX_5$ takes the de Sitter
hyperboloid $-X_0^2+\sum_{i=1}^4X_i^2=H^{-2}$ to the sphere
$\sum_{i=1}^5X_i^2=H^{-2}$~\cite{Rajaraman:2010xd,Gorbenko:2019rza}.
Its volume is $V_4=8\pi^2/(3H^4)$. For a constant field the action is
$V_4 V_0(\Phi)$. In the simulations we include the gradients,
\begin{equation}
 S_E=\int_{S^4}{\rm d}V\,
 \left[|\nabla\Phi|^2+m_0^2|\Phi|^2+\lambda_0|\Phi|^4\right].
 \label{sm:s4action}
\end{equation}
We expand $\Phi$ in orthonormal harmonics with eigenvalues
$p_\ell^2=H^2\ell(\ell+3)$ of $-\nabla^2$, retaining $\ell\le L$.
We integrate the quartic term with a quadrature exact through degree $4L$
and sample the coefficients by Hamiltonian Monte Carlo~\cite{Caravano:2026pfg}.
At each mass we use four independent chains. Varying $L$ at fixed $\lambda_0$
need not keep the renormalized coupling fixed.

\subsection{Estimating the angular decay rate}
\label{sm:rateest}

For each degree $\ell$ we form the two-point matrix $C_\ell$ of the harmonic
coefficients of $\Phi$ and $\Phi|\Phi|^2$, averaging over the degenerate
harmonics. For a single scalar of mass $M$ the power per harmonic is
proportional to $(p_\ell^2+M^2)^{-1}$. The ratio of the powers at $\ell=1$ and
0 is then $M^2/(4H^2+M^2)$. The corresponding long-wavelength mode in de Sitter
space decays as $e^{-\Delta Ht}$ with
$\Delta(3-\Delta)=M^2/H^2$~\cite{Bros:1995js,Loparco:2023rug}.

On the slowly decaying branch, a smaller ratio means a slower decay.
We choose the linear combination of operators that minimizes this ratio.
Assuming that one mode dominates the resulting correlator gives
\begin{equation}
 q=\min_{\mathbf v\ne0}
 \frac{\mathbf v^\dagger C_1\mathbf v}{\mathbf v^\dagger C_0\mathbf v},
 \qquad
 \frac{\Gamma_{\rm corr}}{H}=\frac32-\sqrt{\frac94-\frac{4q}{1-q}}\,.
 \label{sm:s4rate}
\end{equation}
For each $(L,\lambda_0)$ we interpolate linearly between the two masses
bracketing $\Gamma_{\rm corr}/H=\pi^2/60$. We use the same weights for the
observables below. No fit to the distribution of the field enters this step.

\subsection{Radial fluctuations and winding}
\label{sm:winding}

Let $u=|\bar\Phi|^2$, where $\bar\Phi=V_4^{-1}\int {\rm d}V\,\Phi$.
The measure in the complex plane is proportional to $\mathrm{d}u\,{\rm d}\theta$.
The reference values in Fig.~\ref{fig:foursphere} of the Letter follow from
\begin{equation}
 U=\frac{I_0 I_2}{I_1^2},\qquad
 I_j=\int_0^\infty y^j e^{-B(y-1)^2}{\rm d}y,\qquad
 y=\frac{2u}{f_{\rm eff}^2}.
 \label{sm:s4u}
\end{equation}
This gives $U\simeq1.30$ at $B=1$. Rescaling $y$ by $\sqrt B$ gives
$U\to\pi/2$ in the pure quartic limit. For the local ratio we instead average
$|\Phi(x)|^2$ and $|\Phi(x)|^4$ separately over the sphere and over
configurations. At $L=4$ and $\lambda_0=300$ we find $U_{\rm loc}\simeq1.48$.

To check for zeros we restrict the field to the circle
$HX=(\cos t,\sin t,0,0,0)$. With $z=e^{it}$ the function $z^L\Phi(t)$
is a polynomial. By the argument principle the phase winding is the number
of its roots inside the unit circle, counted with multiplicity, minus $L$.
In a separate scan at the same rate, with $L=4$ and $\lambda_0=300$, we find
nonzero winding in about two out of five configurations. This establishes the
presence of zeros on the four-sphere. The spatial calculation in
Sec.~\ref{sm:lat} tests whether winding persists through reheating.

\subsection{Sampling and comparison with the stochastic rate}
\label{sm:ratecomparison}

We repeat the interpolation in a blocked jackknife. We flag a point if either
bracketing mass has a split $\widehat R>1.01$ or a bulk effective sample size
below 400. This affects $L=12,16$ at $\lambda_0=30$ and $L=8,12,16$ at
$\lambda_0=100,300$. All twelve remaining values of $U$ exceed the $B=1$ reference.

For comparison only, we fit $p(u)\propto\exp[-V_4(m_{\rm fit}^2u+\lambda_{\rm fit}u^2)]$
to the first two moments of $u$. We normalize the field using the slope of the
inverse propagator between $\ell=0$ and 1 and solve Eq.~\eqref{eq:SMradial}
with the resulting potential. The mean ratio $\Gamma_{\rm corr}/\Gamma_{\rm FP}$
over the 20 points is about $1.1$. In a separate check at $L=4$ and
$\lambda_0=300$, using $\ell=1$ and 2 instead shifts the ratio from about
$1.1$ to $0.9$. We therefore treat $\lambda_R=8$ as an independent benchmark.

\clearpage
\section{Phase decorrelation of the QCD axion}
\label{sec:SMqcd}
\label{sm:qcdexample}

To obtain Fig.~\ref{fig:fa_HI} of the Letter, we vary $\alpha$ at fixed $A_s$
and $N_*=55$. Write $\gamma(y)=\Gamma_{\rm FP}/H$ for the rate in
Eq.~\eqref{eq:SMradial} at $y=Kf_a/H$ and $\lambda_R=8$.
On the plateau $H\simeq H_I$ and $K/K_*\simeq(N_*/N)^{n/2}$.
The critical value $s_n=K_*f_c/H_I$ therefore satisfies
\begin{equation}
 \int_{45}^{55}\gamma\!\left[s_n(55/N)^{n/2}\right]{\rm d}N
 =\frac{\pi^2}{6},\qquad f_c\simeq s_n H_c^n H_I^{1-n}.
 \label{eq:SMqcd}
\end{equation}
Here $H_c$ is defined in Eq.~\eqref{eq:Hc} of the Letter. For $n=1$ we find
$s_1\simeq0.31$, giving $f_c\simeq2.9\times10^{13}\,{\rm GeV}$ independently
of $H_I$ to this order. For $n=2$ the curve ends where $H_I=K_*M_{\rm Pl}$,
or $H_I\simeq H_c^2/M_{\rm Pl}$.

At the cross in the figure, $f_a/H_I=50$. For $K=1$ the radial mode is
heavy. From Eq.~\eqref{eq:SMfixed} the first harmonic loses a fraction
$1-\exp[-5(H_I/(2\pi f_a))^2]\simeq5\times10^{-5}$ of its amplitude.
For $n=1$, $K_*f_a/H_I\simeq5\times10^{-4}$ and the barrier is negligible
over the same interval. The pure quartic rate in Sec.~\ref{sm:fixedrate}
then gives a remaining amplitude of about $e^{-3}\simeq0.05$.
Near the end of inflation $K$ changes too rapidly to extrapolate this
estimate to the time when the barrier rises.

\section{Winding during inflation and reheating}
\label{sm:lat}

For the three benchmarks in Table~\ref{tab:benchmarks} of the Letter we evolve
$u=\sqrt{2}\chi/f_a$ in periodic boxes. At pivot exit each box lies within one
Hubble patch. We draw a uniform phase common to the box and sample
$|u|^2\geq0$ with density proportional to $\exp[-B_*(|u|^2-1)^2]$.
We use 256 realizations per benchmark and the same random draws across benchmarks.

\subsection{Stochastic evolution and string identification}
\label{sm:noise}

Between additions of noise we neglect gradients and $\mathrm{d}^2u/{\rm d}\tau^2$
in Eq.~\eqref{eq:SMfield}. With $\tau=\ln a$ the drift is
\begin{equation}
 \frac{{\rm d}u}{{\rm d}\tau}=
 \frac{\lambda_R(Kf_a/H)^2}{3-\epsilon_H+2\,{\rm d}\ln K/{\rm d}\tau}
 (1-|u|^2)u\,.
 \label{sm:latdrift}
\end{equation}
This changes only the radius. We add independent Gaussian fluctuations to
the two real components between half steps of the drift. A mode enters at
$k=aH/2$ with amplitude evaluated at horizon exit, $k=a_{\rm ex}H_{\rm ex}$.
Each logarithmic shell contributes variance
$[H_{\rm ex}/(2\pi K_{\rm ex}f_a)]^2{\rm d}\ln k$ per component in the
light-field approximation. Modes longer than the box give a common fluctuation.

On the $48^3$ grid the fundamental mode leaves the horizon at $N_1+3$.
At $N_1$ we smooth both components with $W(k)=\exp(-k^2R_s^2/2)$, where
$R_s=2/(a_1H_1)$ and the subscript 1 denotes $B=1$. We sum the phase
differences, reduced to $[-\pi,\pi)$, around each plaquette. A sum of
$\pm2\pi$ gives an oriented string segment. If several segments enter a cell
we pair them randomly with the outgoing segments. A closed path wraps if
its net displacement on the unwrapped lattice is nonzero.

\subsection{Evolution through reheating}
\label{sm:follow}

We continue the 21 selected realizations to $B=2$ using the unsmoothed field,
increasing the resolution as shorter modes enter. We then project onto the
$48^3$ grid, apply the same comoving filter once and evolve Eq.~\eqref{eq:SMfield}
with gradients and acceleration. We set $\ddot\chi=0$ only to initialize
$\dot\chi$. We use a nearest-neighbor Laplacian and leapfrog time integration.

Starting with $\rho_r=0$ at the end of inflation, we add $\Gamma_\varphi\dot\varphi$
to the inflaton equation and $\rho_r$ to the Friedmann equation of
Sec.~\ref{sec:backgroundsim}. We take
\begin{equation}
 \dot\rho_r+4H\rho_r=\Gamma_\varphi\dot\varphi^2,\qquad
 \Gamma_\varphi=0.1H_{\rm end}
 \left[1-e^{-m_\varphi^2(t-t_{\rm end})^2}\right],
 \qquad m_\varphi^2=V_{\rm inf}''(0).
 \label{sm:latreheat}
\end{equation}
The signed winding of each plaquette in the 21 boxes is unchanged between
the end of inflation and the time when radiation accounts for $90\%$ of
the energy density. This tests winding on the smoothing scale.
Individual string cores are unresolved. We neglect thermal corrections to
the PQ potential. Section~\ref{sm:gw} discusses this assumption for instantaneous reheating.

\subsection{Box size and horizon reentry}
\label{sm:volume}

We estimate the separation of wrapping strings from
$D_{\rm wrap}=\langle\ell_{\rm wrap}/V\rangle^{-1/2}$, including boxes
with no wrapping in the average. At $f_a=5\times10^{14}\,{\rm GeV}$,
tripling the box side at nearly fixed lattice spacing changes $H_1D_{\rm wrap}$
from 120 to 265, although the total length per unit volume changes little.

We therefore use the phase correlation length as a reference scale.
Two patches with a common phase at horizon exit each contribute one decay
amplitude to their subsequent correlation if their fluctuations are independent.
Keeping only the slowest angular mode gives
\begin{equation}
 C_\theta(r_{\rm p})\simeq
 \exp\!\left[-2\int_{N_1}^{N_{\rm p}}
 \frac{\Gamma_{\rm FP}}{H}\,{\rm d}N\right],\qquad
 r_{\rm p}=\frac{a_1}{a_{\rm p}H_{\rm p}}
 =\frac{e^{N_{\rm p}-N_1}}{H(N_{\rm p})}.
 \label{sm:latphase}
\end{equation}
Setting $C_\theta=1/e$ gives Eq.~\eqref{eq:decorrelation} of the Letter.
We also average $\cos(\theta_1-\theta_2)$ over sites, lattice axes and
realizations at fixed separation. In 64 boxes of $144^3$ sites per benchmark
we find the first $1/e$ crossing at 90 to 110 Hubble radii, compared
with 20 to 25 from Eq.~\eqref{sm:latphase}. The phase correlation length alone
does not fix the density of long strings.

\section{Gravitational waves from the returning string network}
\label{sm:gw}

For Fig.~\ref{fig:gw} of the Letter we assume instantaneous reheating.
The finite decay rate in Eq.~\eqref{sm:latreheat} enters only the winding
calculation. Converting the inflaton energy to radiation gives
$T_{\rm RH}=[90/(\pi^2g_*)]^{1/4}\sqrt{M_{\rm Pl}H_{\rm end}}
\simeq1.9\times10^{15}\,{\rm GeV}$ for $g_*\simeq107$.
At $K=1$ the leading thermal mass from the PQ self-coupling alone would give
$m^2(0,T)\simeq\lambda_R(T^2/3-f_a^2)$ in equilibrium. The corresponding
estimate $T_c\simeq\sqrt{3}\,f_a$ lies below $T_{\rm RH}$ for all three
benchmarks. We assume the PQ sector remains sufficiently cold and weakly
coupled to the bath that reheating preserves the winding.

\subsection{Reentry and emission}
\label{sm:reentry}

With $a_0=1$, the phase correlation scale reenters when
$a_{\rm re}H_{\rm re}=a_{\rm end}e^{-N_{\rm p}}H(N_{\rm p})$.
The emission peak at physical wave number $10H_{\rm re}$ redshifts to
\begin{equation}
 \nu_{\rm re}=\frac{10a_{\rm re}H_{\rm re}}{2\pi}
 =\nu_{\rm end}\,e^{-N_{\rm p}}\frac{H(N_{\rm p})}{H_{\rm end}}\,.
 \label{sm:gwfreq}
\end{equation}
The spectra in the Letter set the last ratio to unity. On the numerical
background it is about $1.8$ for all three benchmarks, raising the turnover
frequencies by the same factor at fixed delay.

We neglect emission before reentry. While the strings are stretched by the
expansion, their physical length per unit volume falls as $a^{-2}$.
During radiation domination $t\propto a^2$, so we model the approach to
scaling by~\cite{Gorghetto:2018myk,Gorghetto:2021fsn}
\begin{equation}
 \xi\equiv\frac{t^2\ell_{\rm s}}{V}
 =\min\!\left[\xi_{\rm p}\left(\frac{a}{a_{\rm re}}\right)^2,
 \xi_{\rm sc}\right],\qquad
 \xi_{\rm sc}=0.24\,\mathcal L,\quad \mathcal L=\ln(f_a/H).
 \label{sm:gwdensity}
\end{equation}
We use $f_a$ for the core scale inside the logarithm. The assumed initial
density $\xi_{\rm p}=0.014$ corresponds to a mean separation
$t_{\rm re}/\sqrt{\xi_{\rm p}}$ of about four Hubble radii. The lattice
simulations end well before reentry and do not determine this input.

We assume the same power per unit length before and after scaling at fixed
$H$. For a wave observed at frequency $\nu$, let $x=2\pi\nu/(aH)$ at emission.
Our emission spectrum $F(x)=10\,\Theta(x-10)/x^2$ gives a fraction $xF(x)$
of the power per logarithmic frequency interval. Redshifting the emitted
energy density to today gives~\cite{Gorghetto:2021fsn}
\begin{equation}
 h^2\Omega_{\rm gw}(\nu)
 =\frac{1}{3M_{\rm Pl}^2H_{100}^2}\int {\rm d}\ln a\,
 a^4\frac{\Gamma_g}{H}xF(x),\qquad
 \Gamma_g=8\pi^3 r_g G f_a^4 H^3\xi\,\mathcal L^3 ,
 \label{sm:gwintegral}
\end{equation}
where $r_g=0.26$, $G=(8\pi M_{\rm Pl}^2)^{-1}$ and
$H_{100}=100\,{\rm km\,s^{-1}\,Mpc^{-1}}$.
For the post-inflationary reference spectrum we use $\xi_{\rm sc}$ throughout.

\subsection{Turnover frequency}
\label{sm:emission}

Holding the logarithm and the relativistic degrees of freedom fixed gives
$a_{\rm sc}/a_{\rm re}=\sqrt{\xi_{\rm sc}/\xi_{\rm p}}$ at the onset of scaling.
A frequency $\nu$ first receives power at $a_\nu=a_{\rm re}\nu_{\rm re}/\nu$.
For $a_{\rm re}<a_\nu<a_{\rm sc}$, splitting Eq.~\eqref{sm:gwintegral} at
$a_{\rm sc}$ gives a ratio $2z-z^2$ to the reference spectrum, where
$z=a_\nu/a_{\rm sc}$. Setting the ratio to one half gives
$\nu_{\rm t}/\nu_{\rm re}\simeq(2+\sqrt{2})\sqrt{\xi_{\rm p}/\xi_{\rm sc}}$.
This accounts for the offset of about two $e$-folds in Eq.~\eqref{eq:ft}
of the Letter. The offset depends on the assumed string density. The shaded bands in Fig.~\ref{fig:gw} are illustrative and carry no statistical interpretation.
\end{document}